\documentclass{article}
\usepackage[british]{babel}
\usepackage[margin=1in]{geometry}
\usepackage{amsmath,amssymb}
\newcommand{\bbI}{\mathbb{I}}
\usepackage{graphicx,booktabs,array,tabularx}
\usepackage[round]{natbib}
\usepackage[hidelinks]{hyperref}
\usepackage{cleveref}
\usepackage{caption}
\usepackage[section]{placeins}
\usepackage{float,needspace,etoolbox}
\crefname{appendix}{Appendix}{Appendices}
\Crefname{appendix}{Appendix}{Appendices}
\AtBeginEnvironment{table}{\small\renewcommand{\arraystretch}{1.08}}
\newcommand{\papertitle}{Store of Value or Settlement Asset? Stablecoin Use Among Highly Active Ethereum Wallets}
\hypersetup{pdftitle={\papertitle},pdfauthor={Benjamin Gillen, Gourab Mukherjee, Austin Pollok}}
\let\printtitle\papertitle
\patchcmd{\printtitle}{? }{?\\}{}{}
\title{\vspace{-1.25em}\printtitle}
\author{Benjamin Gillen\textsuperscript{1}\qquad Gourab Mukherjee\textsuperscript{2}\qquad Austin Pollok\textsuperscript{2,3}\\[.35em]
  \footnotesize\textsuperscript{1}\,Department of Mathematics, University of Southern California, Los Angeles, California, USA\\[-2pt]
  \footnotesize\textsuperscript{2}\,Department of Data Sciences \& Operations, University of Southern California, Los Angeles, California, USA\\[-2pt]
  \footnotesize\textsuperscript{3}\,Department of Finance \& Business Economics, University of Southern California, Los Angeles, California, USA}
\date{December 16, 2026}

\begin{document}
\maketitle

\begin{abstract}
We consider the use of dollar-denominated stablecoins as settlement assets and stores of value. Financial intermediaries that settle transactions require sufficient liquidity to meet payment obligations, whereas those holding stablecoins for customers must safeguard the assets entrusted to them. Distinguishing between these uses is difficult, as blockchain records provide limited information about the economic purpose of transfers. We study stablecoin circulation and retention at $1{,}000$ highly active Ethereum addresses over 2020--2024. We model weekly transfer activity, total flow and flow imbalance using generalised linear mixed models. Since stablecoins are fungible, we reconstruct holding times and subsequently fit a two-part model accommodating immediate departures and right censoring. We find that inflows and outflows closely match in $70.2\%$ of weekly observations with stablecoin activity and that, under our reconstruction, $76.3\%$ of incoming value leaves the receiving wallet within 24 hours. Mean transfer volume increases significantly during the Terra--Luna collapse, the failure of the cryptocurrency exchange FTX and the temporary loss of USD Coin's dollar peg following the failure of Silicon Valley Bank. At comparable transfer volumes, we find little evidence of greater flow imbalance. Our findings provide stronger evidence for settlement than for long-term retention among the wallets we study.
\end{abstract}

\begin{quote}
\end{quote}

\section{Introduction}

Stablecoins are cryptocurrencies designed to track the value of a reference asset, most commonly the US dollar. By September 2025, their aggregate market capitalisation had reached approximately $\$300$~billion, roughly double its level in 2024 \citep{adrian2025understanding}. Dollar-denominated stablecoins are widely used in cryptocurrency trading, lending and borrowing, as well as in cross-border payments, including remittances \citep{liao2022growth,adrian2025understanding}. The growth of the stablecoin market and the increasing interest of financial institutions in providing stablecoin payment and settlement services have attracted the attention of central banks and financial regulators \citep{fsb2023global,adrian2025understanding}.

\begin{figure}[H]
\centering
\includegraphics[width=\linewidth]{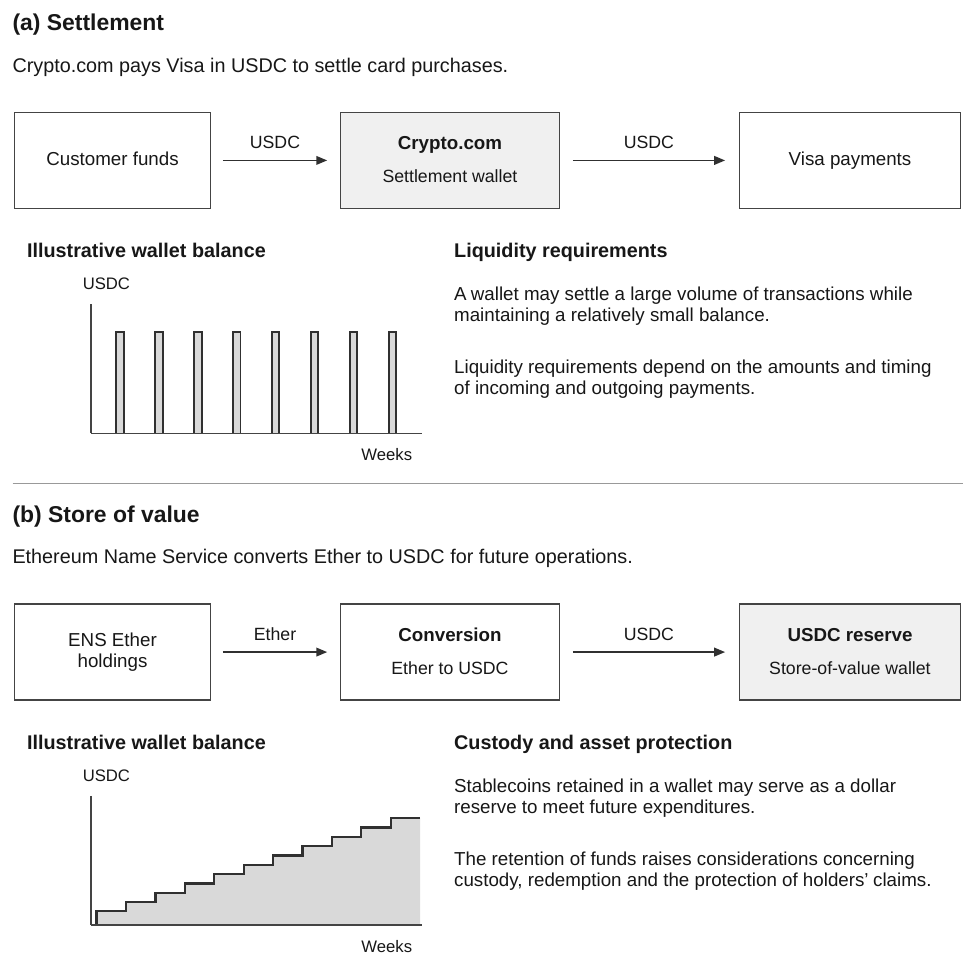}
\caption{Illustrative uses of USD Coin (USDC) as (a) a settlement asset and (b) a store of value. Crypto.com used USDC to settle payments to Visa \citep{visa2021settlement}, while the Ethereum Name Service converted Ether into USDC to fund future operating expenses \citep{ensdao2023usdc,ensdao2025reserve}. The wallet balances are hypothetical and illustrate the corresponding patterns of circulation and retention.}
\label{fig:study_design}
\end{figure}

Two monetary functions of stablecoins are of particular interest to us: their use as a means of settlement and as a store of value. By settlement, we mean the transfer of funds to complete a payment or financial transaction. A cryptocurrency exchange, for instance, may receive stablecoins from a buyer and transfer them to a seller to settle a trade. An investor, on the other hand, may hold the proceeds of a cryptocurrency sale in stablecoins between trades without transferring funds to a bank account \citep{liao2022growth}. \Cref{fig:study_design} illustrates these two uses of USD Coin (USDC).

The extent to which stablecoins are used for settlement or held as a store of value has implications for liquidity management and the safeguarding of customer assets. For a financial intermediary that settles payments, liquidity requirements depend on both the amounts and the timing of incoming and outgoing payments. Even when daily inflows and outflows balance, payments may fall due before the corresponding funds arrive. Financial intermediaries may also hold stablecoins on behalf of their customers \citep{fsb2023multifunction}. In this case, the security of custody arrangements and the protection of customers' claims are of particular concern to financial regulators \citep{fsb2023global}.

Distinguishing between these two uses of stablecoins presents several empirical challenges. Blockchain transaction records identify the sending and receiving addresses, the amount transferred and the timestamp of the block containing the transaction, but provide limited information about its economic purpose. A financial institution may operate several wallets and transfer funds between them without making a payment on behalf of a customer. Furthermore, since stablecoins are fungible, we cannot directly determine how long individual units of a stablecoin remain in a wallet.

In this paper, we study the circulation and retention of US dollar stablecoins on Ethereum, which accounts for the largest share of the stablecoin market. We select the $1{,}000$ Ethereum addresses, hereafter referred to as wallets, that most frequently sent or received at least $\$1$ in Ether, Ethereum's native cryptocurrency, between January 2020 and December 2024. Selecting wallets on the basis of their Ether transfer activity allows us to study stablecoin use without requiring prior activity in stablecoins. Our sample includes wallets associated with centralised exchanges, market makers, decentralised finance (DeFi) protocols and bridges that facilitate transfers between blockchains.

We use bridges as a benchmark for stablecoin retention on Ethereum. A common mechanism for transferring assets between blockchains involves locking tokens on the original blockchain and issuing corresponding tokens on the destination blockchain \citep{lee2022bridge}. The original tokens may therefore remain in a bridge wallet for an extended period while their counterparts circulate on another blockchain. The extent to which bridges retain stablecoins varies, however, as some operate without locking the original tokens \citep{augusto2024interoperability}.

We study the circulation and retention of stablecoins by examining how closely weekly inflows and outflows match and how long wallets retain the funds they receive. We develop separate statistical models for these two aspects of wallet activity.

\begin{enumerate}
\renewcommand{\labelenumi}{(\roman{enumi})}
\item For a wallet used to settle transactions, we would expect increases in inflows to be accompanied by corresponding increases in outflows. For weeks with stablecoin activity, we measure flow imbalance by dividing the absolute difference between inflows and outflows by their sum (total flow). We classify flows as balanced when this measure is less than $10\%$. We use generalised linear mixed models to study weekly activity, asset use, total flow and imbalance. Random intercepts account for persistent differences across periods of wallet activity, including separate periods for the same wallet. Since larger flows tend to be more closely balanced, we compare flow imbalance across wallet categories at common levels of total flow.

\item A wallet may receive and transfer similar amounts of stablecoins over the course of a week while retaining a substantial balance. To examine how quickly newly received funds circulate, we reconstruct holding times separately for each wallet and stablecoin. We first match inflows and outflows within the same transaction. We then match remaining outflows against the opening balance and earlier receipts in order of arrival. We fit a two-part model to the reconstructed holding times. A logistic regression models the probability that funds leave the wallet in the block in which they arrive. For funds held beyond the arrival block, we use a lognormal accelerated failure time model that accounts for right censoring at the end of the study. We weight each portion of an inflow by its dollar value in both models.
\end{enumerate}

We find that weekly inflows and outflows closely match in $70.2\%$ of observations with stablecoin activity. Under our reconstruction, $76.3\%$ of incoming stablecoin value leaves the receiving wallet within 24 hours. Both findings are consistent with the use of stablecoins for settlement among the wallets we study.

Our statistical models allow us to examine how the evidence for settlement varies across wallet categories after accounting for differences in transfer volume, calendar conditions, stablecoin and arrival week, where applicable (\Cref{tab:category_profiles}). Centralised exchanges and other identified wallets have significantly shorter median positive holding times than bridges. Market makers and unidentified wallets have both shorter median positive holding times and a higher probability of balanced weekly flows. At DeFi protocols and token contracts, balanced weekly flows and departures within the arrival block are significantly more likely than at bridges.

During periods of financial stress, an increase in stablecoin transfer activity may reflect the accumulation or liquidation of stablecoin holdings, as well as increased demand for settlement. To examine whether increases in transfer activity are accompanied by greater flow imbalance, we extend the weekly flow model to include indicators for six market events. During the Terra--Luna collapse, the failure of the cryptocurrency exchange FTX and the temporary loss of USDC's dollar peg following the failure of Silicon Valley Bank, mean total flow is significantly higher than its fitted calendar baseline. At comparable levels of total flow, we find little evidence of greater mean imbalance during these three episodes, consistent with increased settlement activity.

We review the related literature in \Cref{sec:lit} and describe the data and construction of our measures in \Cref{sec:data}. We present the statistical models in \Cref{sec:model}, report the results in \Cref{sec:results} and discuss their implications in \Cref{sec:discussion}.

\section{Related literature}\label{sec:lit}
\interlinepenalty=10000 %

Our paper contributes to four strands of research in economics and finance concerning the monetary functions of cryptocurrencies, differences in cryptocurrency use across market participants, the measurement of monetary circulation and the behaviour of stablecoin markets during periods of financial stress.

First, several studies examine whether cryptocurrencies fulfil the traditional functions of money. Using account-level transaction data, \citet{baur2018bitcoin} find that speculative investment was the predominant use of Bitcoin in their sample. \citet{liao2022growth} discuss the use of stablecoins in cryptocurrency trading, payments and liquidity management. One attraction of stablecoins is the prospect of lower payment costs \citep{catalini2022simple}. \citet{bertsch2023stablecoins} models how the transactional benefits of holding stablecoins influence adoption. Using weekly US data, \citet{ahmed2026are} find that increases in bank deposit rates predict slower growth in stablecoin market capitalisation, consistent with substitution between bank deposits and stablecoins. Given the potential for stablecoins to substitute for bank deposits, we examine whether stablecoins at highly active Ethereum wallets are used primarily to store value or to settle transactions.

Second, cryptocurrency holdings and transaction activity vary considerably across market participants. \citet{jahanshahloo2026microscope} document these differences across categories of Bitcoin users and over time. For stablecoins, \citet{mizrach2025stablecoins} finds that centralised and decentralised exchanges feature prominently among both the most active addresses and the largest holders. \citet{gadzinski2026stablecoins} identify exchanges and other financial intermediaries as central participants in stablecoin transaction networks. A single Ethereum transaction can combine several financial activities, including trading, lending, arbitrage and the \mbox{provision of liquidity} \citep{schar2026anatomy}. Visa adjusts stablecoin transfer volumes by filtering out likely \mbox{automated activity}, including some forms of arbitrage and market making \citep{sheffield2024making}. We retain automated transfers because these activities may involve settlement. We examine whether differences in weekly flow balance across wallet categories persist after accounting for total flow and calendar conditions. In comparing holding times, we account for the stablecoin and the week of receipt.

Third, our analysis of holding times draws on the literature on monetary circulation. A dollar that changes hands several times in a day contributes more to the volume of payments than one that remains in the same account. \citet{wang2003holding} formalise this intuition by relating the velocity of money to the distribution of holding times. \citet{mattsson2022holding} develop a method for measuring holding times from transaction records and apply it to a community currency in Kenya. For Bitcoin, \citet{pernice2020cryptocurrencies} compare estimates of velocity based on the total supply with estimates based only on coins in active circulation. \citet{decollibus2025microvelocity} reconstruct Ether holding times at individual Ethereum addresses and relate velocity to wealth and network position.

\citet{afonso2011precautionary} model how banks use incoming payments to meet outgoing obligations. \citet{alvarez2023currencies} interpret the large, infrequent sales of Bitcoin by Chivo Wallet in El Salvador as a form of inventory management. \citet{cong2026five} study how stablecoin holders draw down and replenish their balances. Suppose a wallet makes a payment on Monday and receives the same amount on Friday. If these are its only transfers that week, its inflows and outflows match exactly, yet it retains the entire amount received on Friday. To assess the evidence for settlement, we therefore examine both weekly flow balance and reconstructed holding times for stablecoins on Ethereum.

Finally, studies of financial stress document runs on stablecoins and shifts towards those perceived to be safer \citep{anadu2023runs}. \citet{briola2023anatomy} examine selling pressure during the collapse of TerraUSD. \citet{eichengreen2025stablecoin} relate the risk of a devaluation of Tether to transaction velocity and net redemptions. During the temporary loss of USDC's dollar peg, transaction activity became more closely synchronised across stablecoins \citep{sankaewtong2026tracing}. Aggregate figures, however, can conceal differences across markets and participants. \citet{watsky2024primary} distinguish between the issuance and redemption of USDC and trading in secondary markets. \citet{saggese2026stablecoins} find increases in both retail-like deposits and institutionally mediated withdrawals of USDC at Austrian crypto-asset service providers. \citet{dionysopoulos2026cbdc} examine changes in stablecoin supply and search interest following speeches on central bank~digital~currencies. \citet{gillen2025ftx} model daily Ether and stablecoin flows at individual wallets around the failure of FTX. We extend their analysis to a multi-year panel covering six market events. By modelling total flow and flow imbalance separately, we examine whether increases in stablecoin transfer activity during periods of financial stress are accompanied by greater discrepancies between wallet inflows and outflows.

\section{Data: sample, weekly flows, and holding times}\label{sec:data}

\subsection{Sample and data structure}

We obtain Ethereum transaction traces and ERC-20 token transfer logs through Google BigQuery. ERC-20 specifies how to record transfers of fungible tokens on Ethereum. For each transfer, we observe the sending and receiving addresses, the amount, and the block timestamp. We track Ether, including Wrapped Ether (WETH), and nineteen US dollar stablecoins. We value Ether at weekly dollar prices and stablecoins at one dollar per token, even when their market prices deviate from parity.

From approximately $182$ million Ethereum addresses, we select the $1{,}000$ wallets most active in native Ether transfers between January~1, 2020, and January~1, 2025. We rank wallets by the number of transfer incidences, counting each transfer worth at least one US dollar once for the sender and once for the recipient. The one-dollar threshold reduces the influence of unsolicited transfers, test transactions, residual sweeps, and address poisoning \citep{guan2024poisoning,tsuchiya2025poisoning}. Selecting on Ether activity lets us examine stablecoin participation without requiring stablecoin use for inclusion. We use \emph{wallet} and \emph{address} interchangeably, recognising that an individual or institution may control several addresses.

\begin{figure}[!htbp]
\centering
\includegraphics[width=.95\linewidth]{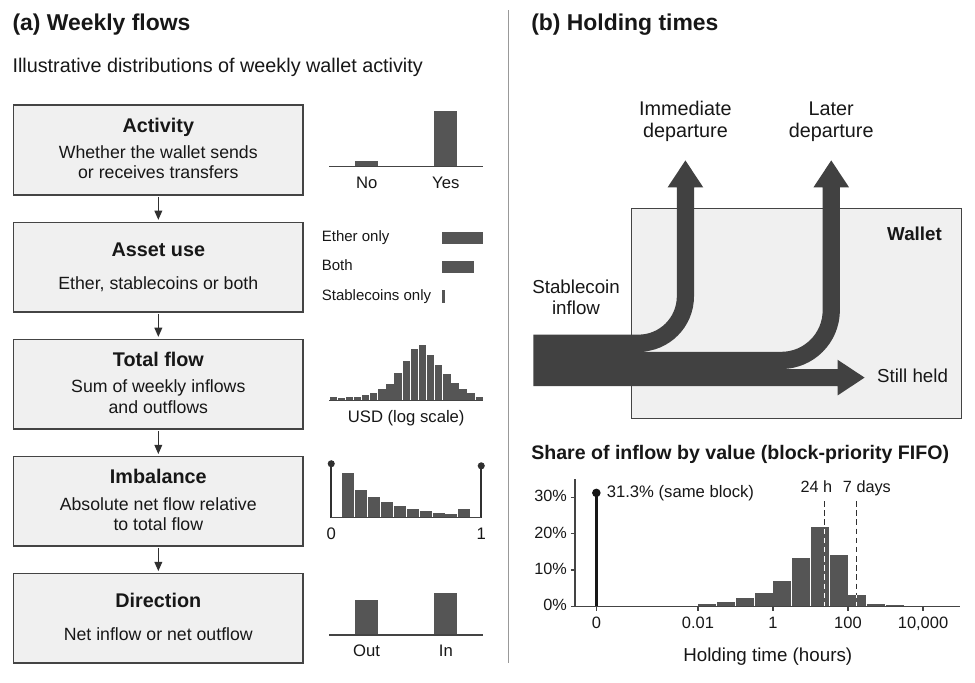}
\caption{Construction of weekly flows and holding times. Panel (a) and the wallet diagram in (b) are schematic. The histogram uses block-priority FIFO (\Cref{tab:holding_robustness}), which matches transfers in the same block before drawing on earlier balances. About $31.3\%$ of incoming value leaves in the arrival block, compared with $25.0\%$ under transaction-first FIFO (\Cref{tab:holding_summary}). Positive holding times are shown on a log scale.}
\label{fig:weekly_panel}
\end{figure}

Using public address labels and manual inspection, we classify wallets as centralised exchanges, market makers, DeFi/token contracts, bridges, other identified wallets, and unidentified wallets. The selected wallets account for $48.4\%$ of eligible Ether transfer incidences. Excluding mints and burns, these wallets account for $37.8\%$ of the dollar value transferred in the nineteen stablecoins on Ethereum. Of the $1{,}000$ wallets in our sample, $642$ receive stablecoins, with cumulative recorded inflows of approximately $\$5.77$ trillion. We use the transfer records to measure weekly flows and reconstruct holding times (\Cref{fig:weekly_panel}). \Cref{app:data_construction} describes the classification rules and transfer filters and lists the stablecoins.

\subsection{Decomposing weekly flows}\label{sec:reparam}\label{sec:weekly}

We aggregate transfers worth at least one dollar by wallet and week. Extended inactivity may indicate that a wallet has fallen out of use. We divide each wallet's history into \emph{observation periods} separated by at least $28$ consecutive weeks without a recorded flow in either asset. A wallet can contribute several such periods. Each runs from the first active week to the last. We record zero flows for shorter spells of inactivity within a period. The resulting panel covers $260$ weeks and contains $122{,}511$ weekly observations across $1{,}163$ observation periods (\Cref{tab:sample_summary}).

\begin{table}[H]
\centering
\normalsize
\setlength{\tabcolsep}{6.13pt}
\begin{tabular}{@{}l@{\quad}rl@{\quad}rl@{\quad}r@{}}
\toprule
\multicolumn{2}{@{}c}{Activity} &
\multicolumn{2}{c}{Asset use} &
\multicolumn{2}{c@{}}{Total flow and imbalance}\\
\cmidrule(r{\tabcolsep}){1-2}\cmidrule(l{\tabcolsep}r{\tabcolsep}){3-4}\cmidrule(l{\tabcolsep}){5-6}
All wallet-weeks & 122,511 & Active wallet-weeks & 112,603 & Stablecoin-active wallet-weeks & 49,617\\
\quad Active & 91.9\% & \quad Ether only & 55.9\% & \quad Mean total flow (USD million) & 232\\
\quad Inactive & 8.1\% & \quad Ether and stablecoins & 43.1\% & \quad Median imbalance & 0.023\\
 & & \quad Stablecoins only & 0.9\% & \quad Exactly offsetting flows ($I=0$) & 8.9\%\\
 & & & & \quad One-sided flows ($I=1$) & 9.1\%\\
\bottomrule
\end{tabular}
\par
\caption{Summary statistics for weekly wallet activity, asset use, total stablecoin flow, and flow imbalance.}
\label{tab:sample_summary}
\end{table}

\interlinepenalty=0
In a given week, a wallet may be inactive, transfer only Ether, transfer only stablecoins, or transfer both (\Cref{fig:weekly_panel}a). Let $Y^{a,\mathrm{in}}_{it}$ and $Y^{a,\mathrm{out}}_{it}$ denote the dollar values of incoming and outgoing transfers, respectively, in observation period $i$ and calendar week $t$, where $a=E$ denotes Ether and $a=S$ denotes stablecoins. For stablecoins, we aggregate transfers across the nineteen tokens. For weeks with activity in asset $a$, we define
\begin{equation}
F^a_{it}=Y^{a,\mathrm{in}}_{it}+Y^{a,\mathrm{out}}_{it},
\qquad
I^a_{it}=\frac{|Y^{a,\mathrm{in}}_{it}-Y^{a,\mathrm{out}}_{it}|}{F^a_{it}},
\qquad F^a_{it}>0.
\label{eq:weekly_measures}
\end{equation}
Total flow $F$ measures the gross dollar value of transfers into and out of a wallet, while imbalance $I$ measures absolute net flow relative to total flow. Exactly offsetting flows correspond to $I=0$, one-sided flows to $I=1$, and partially offsetting flows to $0<I<1$.

To allow for small relative differences between weekly inflows and outflows, we classify a wallet-week as \emph{balanced} if absolute net flow is less than $10\%$ of total flow ($I<0.1$). We examine sensitivity to thresholds of $5\%$ and $20\%$ in \Cref{tab:weekly_robustness}.

\begin{figure}[H]
\centering
\includegraphics[width=.90\linewidth]{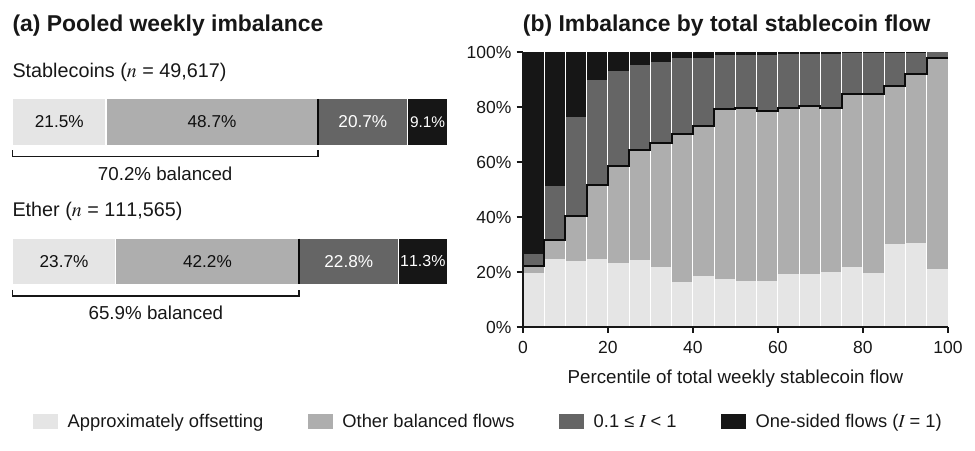}
\caption{Distribution of weekly flow imbalance (\Cref{eq:weekly_measures}). Panel (a) compares Ether and stablecoins. Panel~(b) groups weekly observations with stablecoin activity by total flow, with each bar representing approximately $5\%$ of observations. The two lighter segments represent balanced flows ($I<0.1$). We classify flows as approximately offsetting if imbalance is at most $10^{-6}$ either before or after applying the $\$1$ transfer filter. This accounts for $21.5\%$ of stablecoin observations, compared with $8.9\%$ for exact equality in \Cref{tab:sample_summary}.}
\label{fig:weekly_patterns}
\end{figure}

Flows are balanced in $70.2\%$ of wallet-weeks with stablecoin activity, compared with $65.9\%$ of those with Ether activity (\Cref{fig:weekly_patterns}a). One-sided flows account for $9.1\%$ and $11.3\%$ of the respective observations. The proportion of balanced weeks generally increases with total weekly stablecoin flow, exceeding $50\%$ in all but the three lowest volume groups (\Cref{fig:weekly_patterns}b).

\begin{figure}[!htbp]
\centering
\includegraphics[width=.93\linewidth]{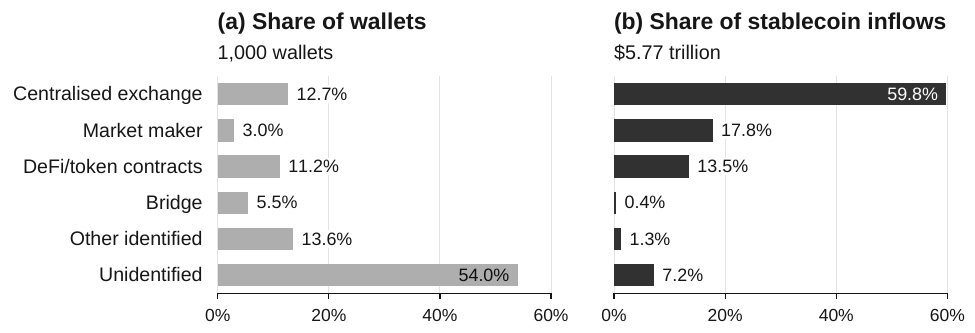}
\caption{Distribution of wallets and stablecoin inflows by wallet category, 2020--2024. Panel (a) shows each category's share of the $1{,}000$ wallets in our sample. Panel (b) shows its share of the approximately $\$5.77$~trillion in recorded stablecoin inflows. Of the $1{,}000$ wallets, $642$ received stablecoins during the study period.}
\label{fig:category_dollars}
\end{figure}

\Cref{fig:category_dollars} compares each category's share of wallets and recorded stablecoin inflow in the sample. Exchanges dominate cumulative inflow, while market makers contribute an outsized share relative to their number. Consequently, frequent pooled balance does not imply that every category has the same circulation pattern.

\begin{figure}[!htbp]
\centering
\includegraphics[width=.97\linewidth]{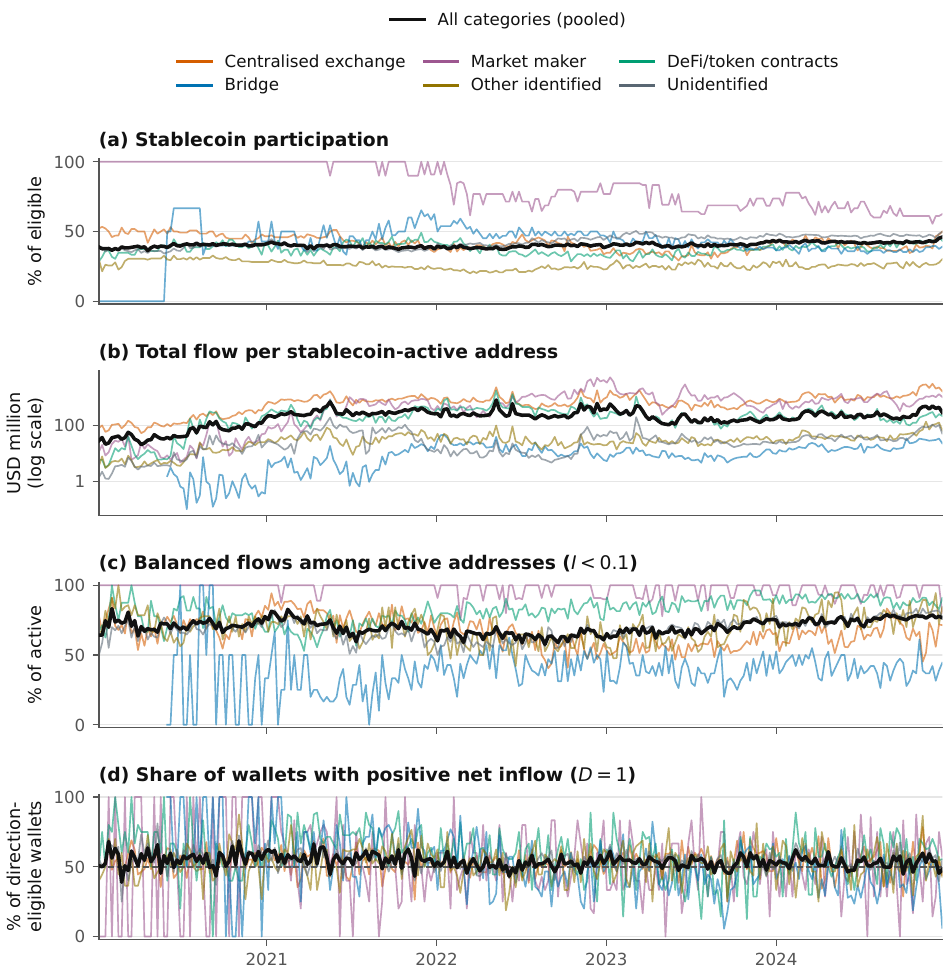}
\caption{Weekly stablecoin activity by wallet category, 2020--2024. Panel (a) shows the proportion of wallets under observation with stablecoin activity. Among active wallets, panel (b) shows mean total flow in millions of US dollars on a logarithmic scale and panel (c) the proportion with balanced flows ($I<0.1$). Panel (d) shows the proportion with positive net inflows ($D=1$) among active wallets with non-zero imbalance. Panels (c) and (d) use the same tolerance for zero imbalance as \Cref{fig:weekly_patterns}. The black line represents the pooled~sample~across~all~six~categories.}
\label{fig:longitudinal_patterns}
\end{figure}

\Needspace{4\baselineskip}
\Cref{fig:longitudinal_patterns} shows how weekly stablecoin participation, total flow, and imbalance vary across categories and over time. The proportion of stablecoin-active wallets with balanced flows tends to be higher among market makers than among bridges. Since larger weekly flows are more often balanced (\Cref{fig:weekly_patterns}b), we compare wallet categories at a given total flow and under the same calendar conditions (\Cref{sec:weekly_model}).

\subsection{Holding times}\label{sec:holding_reconstruction}\label{sec:descriptive_circulation}\label{sec:holding}

A wallet may finance a payment from recent receipts \citep{afonso2011precautionary} or from accumulated balances \citep{cong2026five}. Since stablecoins are fungible, the transfer records do not tell us which receipts financed a particular payment. Reconstructed holding times therefore depend on how we match outflows to receipts. Previous studies match outflows to receipts proportionally \citep{mattsson2022holding} or use last-in-first-out accounting \citep{decollibus2025microvelocity}. \Cref{tab:holding_robustness} reports our results under both.

\begin{figure}[!htbp]
\centering
\includegraphics[width=.93\linewidth]{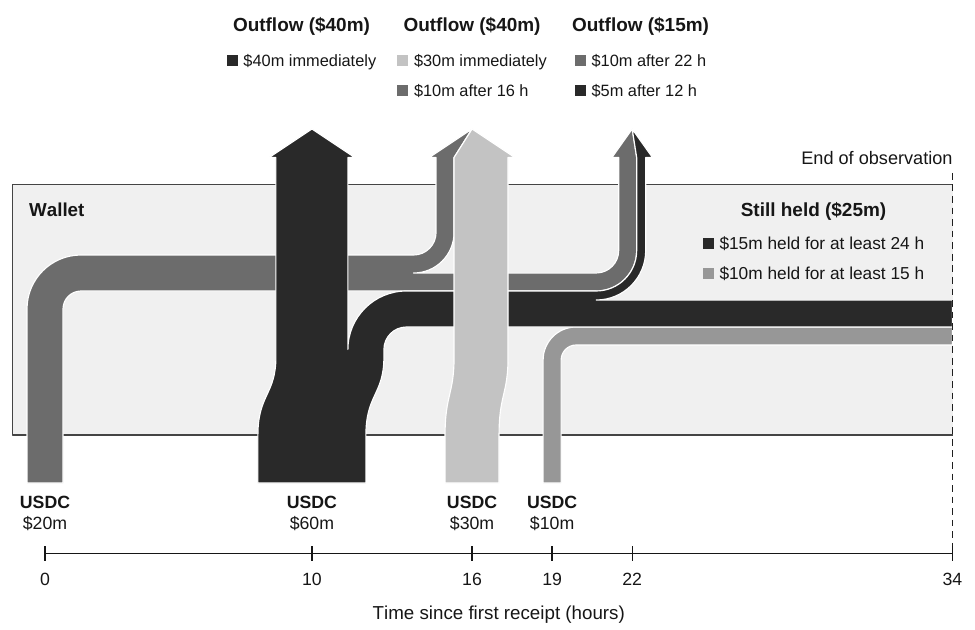}
\caption{Illustration of transaction-first FIFO accounting for hypothetical USDC transfers (\Cref{sec:holding}). The wallet receives $\$120$~million in four transfers and sends $\$95$~million in three. Each shade of grey identifies an inflow. Arrow widths are proportional to the amounts transferred. The $\$40$~million sent at hour~16 comprises $\$30$~million received in the same transaction and $\$10$~million received at hour~0. At the end of the 34-hour observation period, holding times for the remaining $\$25$~million are right censored.}
\label{fig:holding_example}
\end{figure}

We apply transaction-first, first-in-first-out (FIFO) accounting separately to each wallet and stablecoin. A single Ethereum transaction may involve several transfers in which a stablecoin serves as an intermediate settlement asset \citep{schar2026anatomy}. We therefore give priority to matching inflows and outflows within the same transaction. The matched amounts have zero holding time and leave the wallet's net holdings unchanged. For any remaining outflow, we draw first on the recorded opening balance and then on unmatched receipts in order of arrival. We exclude the opening balance from the calculation of holding times because we do not know when these funds arrived. Holding time is the difference between the departure and arrival block timestamps. Separate transactions in the same block can therefore also yield zero holding times. \Cref{fig:holding_example} illustrates the reconstruction.
\FloatBarrier

Let $\mathcal L$ index recorded stablecoin inflows and $a_j$ denote the dollar value of inflow $j\in\mathcal L$. A single inflow may be matched to several outflows. For each portion $n$, let $v_n$ denote its dollar value and $T_n$ its holding time in hours. Let $\mathcal P$ index the portions matched to outflows by the end of the study. The share of all incoming stablecoin value that leaves the wallet within $h$ hours is
\begin{equation}
\mathrm{share}(h)
\;=\;
\frac{\sum_{n\in\mathcal{P}} v_n\,\bbI\{T_n \le h\}}{\sum_{j\in\mathcal{L}} a_j}.
\label{eq:transit_share}
\end{equation}
Under our reconstruction, $25.0\%$ of incoming stablecoin value leaves the wallet in the arrival block, $76.3\%$ within 24 hours, and $97.9\%$ within seven days (\Cref{tab:holding_summary}). Approximately $0.1\%$ remains at the end of the study.

\begin{table}[!htbp]
\centering
\normalsize
\begin{tabular}{@{}l@{\hspace{28pt}}r@{}}
\toprule
Recorded inflow (USD billion) & 5,769.5 \\
Cumulative departures & \\
\quad In the arrival block & 25.0\% \\
\quad Within 24 hours & 76.3\% \\
\quad Within 7 days & 97.9\% \\
Still held at the end of the study & 0.1\% \\
\bottomrule
\end{tabular}
\par
\caption{Reconstructed stablecoin holding times. Shares are percentages of total recorded inflows by value.}
\label{tab:holding_summary}
\end{table}

\begin{figure}[!htbp]
\centering
\includegraphics[width=.94\linewidth]{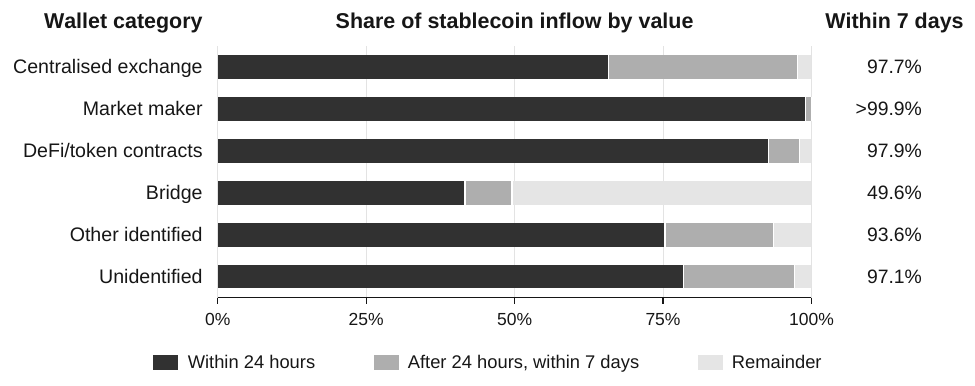}
\caption{Distribution of reconstructed stablecoin holding times by wallet category. The first two segments show the shares of incoming stablecoin value that leave the receiving wallet within 24 hours and after 24 hours but within seven days, respectively. The remainder includes later departures and amounts still held at the end of the study. Percentages to the right report the cumulative share departing within seven days.}
\label{fig:departure_timing}
\end{figure}

Examining holding times by category reveals a further distinction (\Cref{fig:departure_timing}). Just under half of the stablecoin value received by bridges leaves within seven days. The next lowest share is approximately $94\%$ for other identified wallets. The longer holding times at bridges support their use as a retention benchmark on Ethereum as well as motivate our decision to account for wallet category in both models.

\section{Modelling framework for weekly flows and holding times}\label{sec:model}

\subsection{Weekly flow model}\label{sec:factorization}\label{sec:weekly_model}

In calendar week $t$ of observation period $i$, let $Z_{it}$ indicate activity in either asset, $B_{it}$ activity in both, and $C_{it}$ activity in stablecoins alone. Following \Cref{fig:weekly_panel}a, we use logistic regressions to model
\[
\Pr(Z_{it}=1),\qquad
\Pr(B_{it}=1\mid Z_{it}=1),\qquad
\Pr(C_{it}=1\mid Z_{it}=1,B_{it}=0).
\]
The linear predictors for $r\in\{Z,B,C\}$ are
\begin{equation}
\eta^r_{it}=\alpha^r_{G_i}+f^r(t)+\boldsymbol\zeta^{r\top}\boldsymbol X_t+u_i^r.
\label{eq:asset_use_predictor}
\end{equation}
Here, $\alpha^r_{G_i}$ is the intercept for wallet category $G_i$. A natural cubic spline $f^r(t)$ with ten degrees of freedom describes changes over time common to all wallets. The vector $\boldsymbol X_t$ contains the standardised Ether price and the six-month Treasury rate minus the federal funds rate, both lagged one week. The random intercepts $u_i^r$ account for persistent differences between observation periods. These intercepts may correlate across the three regressions, with vectors that are independently and identically distributed across observation periods; that is, $\boldsymbol u_i^P=(u_i^Z,u_i^B,u_i^C)^\top\stackrel{\mathrm{iid}}{\sim}\mathcal N_3(\boldsymbol 0,\boldsymbol\Sigma_P).$ The unstructured covariance matrix $\boldsymbol\Sigma_P$ is estimated from the data and captures the variances and correlation structure of the three observation-period random intercepts.

In weeks when the wallet is active in asset $a\in\{E,S\}$ (indicating Ether and stablecoin, respectively), we model total flow $F^a_{it}$ in \eqref{eq:weekly_measures} using a Gamma distribution with a log link. The linear predictor for the conditional mean is
\begin{equation}
\eta^{F,a}_{it}=\alpha^{F,a}_{G_i}+f^{F,a}(t)+\widetilde f^{F,a}(\tau_{it})+\boldsymbol\zeta^{F,a\top}\boldsymbol X_t+u_i^{F,a}.
\label{eq:weekly_total_flow}
\end{equation}
A natural cubic spline $\widetilde f^{F,a}$ with six degrees of freedom allows total flow to vary with the number of weeks $\tau_{it}$ since observation period $i$ began. We allow the mean-zero Gaussian random intercepts $u_i^{F,E}$ and $u_i^{F,S}$ to be correlated.

Weekly stablecoin flow imbalance has probability masses at zero and one (\Cref{tab:sample_summary}). For stablecoin-active weeks, we model imbalance in three parts. One logistic regression gives the probability of zero imbalance $q^0_{it}=\Pr(I^S_{it}=0)$. A second gives the probability of one-sided flow conditional on positive imbalance $q^1_{it}=\Pr(I^S_{it}=1\mid I^S_{it}>0)$. When $0<I^S_{it}<1$, we assume that $\operatorname{logit}(I^S_{it})\sim\mathcal N(\eta^{I_L}_{it},\sigma_I^2)$. All three linear predictors, indexed by $r\in\{I_0,I_1,I_L\}$, take the form
\begin{equation}
\eta^r_{it} ={}\alpha^r_{G_i}+f^r(t)+\widetilde f^r(\tau_{it}) +\boldsymbol\zeta^{r\top}\boldsymbol X_t+u_i^r +\lambda^r\bigl(\log F^S_{it}-\overline{\log F^S}\bigr).
\label{eq:weekly_imbalance}
\end{equation}
Since weeks with larger stablecoin flows are more often balanced (\Cref{fig:weekly_patterns}b), each predictor includes log total stablecoin flow centred at its sample mean $(\log F^S_{it}-\overline{\log F^S})$. We assume independence among the three mean-zero Gaussian random intercepts. For $0<x<1$, the probability that imbalance falls below $x$ is
\begin{equation}
\Pr(I^S_{it}<x)=q^0_{it}+(1-q^0_{it})(1-q^1_{it})
\Phi\!\left(\frac{\operatorname{logit}(x)-\eta^{I_L}_{it}}{\sigma_I}\right),
\label{eq:balanced_probability}
\end{equation}
where $\Phi$ is the standard normal distribution function and $\sigma_I$ the residual standard deviation on the logit scale. Setting $x=0.1$ gives the probability of balanced flows.

\enlargethispage*{2\baselineskip}
To examine how weekly activity, total flow and imbalance vary around the six market events, we add an indicator for each event window $W_e$ to all eight weekly predictors,
\begin{equation}
\eta^{r,\mathrm{event}}_{it}=\eta^r_{it}+\sum_{e=1}^{6}\delta_e^r\,\bbI\{t\in W_e\}.
\label{eq:weekly_event_predictor}
\end{equation}
For some events, we observe no stablecoin activity in certain wallet categories. We therefore assume that the coefficient for each event is common to all wallet categories within a given regression. For weeks in which a wallet is active in stablecoins, $\exp(\delta_e^{F,S})$ gives the ratio of conditional mean total stablecoin flow during event $e$ to its fitted baseline. A ratio of $1.5$, for example, implies that the expected sum of weekly stablecoin inflows and outflows is $50\%$ above baseline.

Write $\widehat m_{it,e}(j,F^S_{it})$ for the fitted mean at the observed total flow $F^S_{it}$, with event indicator $j$. When $t\in W_e$, the predictor is $\eta^{r,\mathrm{event}}_{it}(j)=\eta^r_{it}+j\delta_e^r$. Averaging the differences across wallet-weeks gives the estimated change in mean imbalance associated with event $e$,
\begin{equation}
\widehat\Delta_e=\frac{1}{n_e}\sum_{(i,t)\in\mathcal A_e}
\left\{\widehat m_{it,e}(1,F^S_{it})-\widehat m_{it,e}(0,F^S_{it})\right\},
\label{eq:event_comparison}
\end{equation}
where $\mathcal A_e$ contains the $n_e$ stablecoin-active wallet-weeks in $W_e$. We give each wallet-week equal weight and report $100\widehat\Delta_e$ in percentage points.

\subsection{Holding-time model}\label{sec:dwellmodel}\label{sec:holding_model}

Under our reconstruction, a quarter of incoming stablecoin value leaves the wallet in the arrival block (\Cref{tab:holding_summary}), so we model immediate departures separately from positive holding times. As in \Cref{sec:holding}, let $v_n$ and $T_n$ denote the dollar value and holding time of inflow portion $n$. Write $x_n=(G_n,k_n,w_n)$ for the receiving wallet's category, the stablecoin, and the arrival week. We model the probability of immediate departure $p_n=\Pr(T_n=0\mid x_n)$ by logistic regression,
\begin{equation}
\operatorname{logit}p_n =a_0+a_{G_n}+b_{k_n}+s_0(w_n).
\label{eq:holding_zero}
\end{equation}
We include a token-specific effect $b_{k_n}$ for each of the 19 stablecoins $k_n$. $w_n$ is the arrival week, appearing in a spline $s_0$ with four degrees of freedom. For positive holding times, we use an accelerated failure time model \citep{kalbfleisch2002statistical} and assume a lognormal distribution,
\begin{equation}
\log T_n=\beta_0+\beta_{G_n}+\gamma_{k_n}+s(w_n)+\sigma\varepsilon_n, \qquad \varepsilon_n \sim\mathcal N(0,1),\quad T_n>0.
\label{eq:holding_nonzero}
\end{equation}
The spline $s$ also has four degrees of freedom. 

Let $F_+(h\mid x_n)$ denote the positive-duration conditional distribution function, with $F_+(0\mid x_n)=0$. For $h\geq 0$, the probability that portion $n$ leaves the wallet within $h$ hours is
\begin{equation}
\Pr(T_n\le h\mid x_n)=p_n+(1-p_n)F_+(h\mid x_n).
\label{eq:holding_probability}
\end{equation}

\subsection{Estimation and uncertainty}\label{sec:estimation}\label{sec:uncertainty}

We fit the three components of the weekly model (activity and asset use, total flow, and imbalance) separately because their parameters are distinct, and their random intercepts are independent across components. In each case we maximise the marginal likelihood, integrating over the observation-period random intercepts. To compare categories, we evaluate \eqref{eq:balanced_probability} at $x=0.1$ over the same stablecoin-active wallet-weeks, retaining their observed total flows and other covariates. We integrate over the fitted random intercept distributions and give each wallet-week equal weight.

We fit both parts of the holding-time model by maximising the log likelihood weighted by the dollar value $(v_n)$ of each inflow portion. Amounts still held at the end of the study are right censored and contribute through the survivor function. We assume that censoring is non-informative conditional on wallet category, stablecoin, and arrival week. For immediate departures, we average fitted probabilities over a common dollar-weighted distribution of stablecoins and arrival weeks. 

We resample wallets with replacement within categories, keeping category counts fixed and retaining all observations for each wallet drawn \citep{field2007bootstrapping}. In each bootstrap sample, we refit the relevant model components. Although \Cref{tab:category_profiles} reports only comparisons with bridges, we construct $95\%$ simultaneous bootstrap confidence intervals across all fifteen category pairs for each outcome separately. Our confidence intervals are conditional on the observed calendar. They do not account for common calendar shocks or dependence between linked addresses.

For the ratios of mean total flow in \Cref{fig:event_imbalance_changes}a, we construct confidence intervals using $500$ bootstrap replicates and a sup-$t$ adjustment across the $24$ event coefficients \citep{montielolea2019simultaneous}. For the changes in mean imbalance in panel (b), we use $5{,}000$ bootstrap replicates to construct percentile intervals with a Bonferroni adjustment for the six events. Nominal simultaneous coverage is $95\%$ for each family of comparisons separately. \Cref{app:estimation_details} gives the likelihoods and details of the category comparisons.

\section{Results: settlement and store-of-value use}\label{sec:results}

\subsection{Weekly flow and holding-time models}\label{sec:res_weekly}

\Cref{tab:category_profiles} compares each of the other five wallet categories with bridges, our benchmark for stablecoin retention. 

At centralised exchanges, inflows and outflows are balanced in $66.5\%$ of weekly observations with stablecoin activity, compared with $40.0\%$ at bridges. After adjustment for total flow and the other covariates, the difference falls from just over $26$ to $5.0$ percentage points and is not statistically significant ($95\%$ simultaneous confidence interval $-12.0$ to $22.1$ percentage points). The estimated probability of immediate departure is also lower at exchanges, although the difference is not statistically significant. The distinction between exchanges and bridges is more apparent for funds held beyond the arrival block. For a given stablecoin and arrival week, the estimated median positive holding time at exchanges is only $2.2\%$ of that at bridges. The $95\%$ simultaneous confidence interval for this ratio lies entirely below one.

\begin{table}[H]
\centering
\small
\setlength{\tabcolsep}{3pt}
\begin{tabular*}{\linewidth}{@{}l@{\extracolsep{\fill}}cccc@{}}
\toprule
 & \multicolumn{2}{c}{Weekly flow model} & \multicolumn{2}{c}{Holding-time model}\\
\cmidrule(lr){2-3}\cmidrule(lr){4-5}
Wallet category & \shortstack{Total flow\\Mean ratio} & \shortstack{Balanced share\\Difference (pp)} & \shortstack{Immediate departure\\Difference (pp)} & \shortstack{Positive holding time\\Median ratio}\\
\midrule
Centralised exchange & $3.9$ & $5.0$ & $-30.5$ & $0.022^{*}$ \\
 & $[0.19,\,79]$ & $[-12.0,\,22.1]$ & $[-69.8,\,8.7]$ & $[9.1{\times}10^{-4},\,0.52]$ \\[4pt]
Market maker & $140^{**}$ & $41.1^{**}$ & $8.4$ & $0.0016^{**}$ \\
 & $[5.3,\,3.7{\times}10^{3}]$ & $[18.8,\,63.4]$ & $[-63.1,\,79.9]$ & $[6.0{\times}10^{-5},\,0.044]$ \\[4pt]
DeFi/token contracts & $2.7$ & $39.4^{**}$ & $55.6^{**}$ & $0.12$ \\
 & $[0.15,\,52]$ & $[21.3,\,57.5]$ & $[12.0,\,99.3]$ & $[0.0037,\,3.7]$ \\[4pt]
Other identified & $0.49$ & $9.6$ & $-4.1$ & $0.0052^{*}$ \\
 & $[0.023,\,11]$ & $[-10.7,\,29.8]$ & $[-61.1,\,53.0]$ & $[9.8{\times}10^{-5},\,0.28]$ \\[4pt]
Unidentified & $4.3$ & $20.5^{*}$ & $26.0$ & $0.019^{*}$ \\
 & $[0.38,\,49]$ & $[4.1,\,36.9]$ & $[-21.5,\,73.5]$ & $[6.1{\times}10^{-4},\,0.61]$ \\[4pt]
\bottomrule
\end{tabular*}
\par
\captionsetup{position=bottom}
\caption{Weekly stablecoin flows and reconstructed holding times. Ratios are category/bridge and differences are category minus bridge in percentage points (pp). Brackets give $95\%$ simultaneous bootstrap confidence intervals across all fifteen category pairs for each outcome. Stars denote $p<0.05$ ($*$) and $p<0.01$ ($**$).}
\label{tab:category_profiles}
\end{table}

Market makers combine higher mean total flow, more frequent balanced weeks, and shorter median positive holding times. They have an estimated mean total flow $140$ times that of bridges; the estimated probability of balanced flows is $41.1$ percentage points higher; and the median positive holding time is $0.16\%$ of bridges. All three differences are statistically significant. Market makers appear to turn over large volumes of stablecoins quickly, with weekly outflows closely matching inflows.

DeFi protocols and token contracts also have significantly higher balanced-flow and immediate-departure probabilities than bridges. The estimated probability of balanced weekly flows exceeds bridges by $39.4$ percentage points (confidence interval $21.3$ to $57.5$). The estimated probability of immediate departure is $55.6$ percentage points higher than at bridges. This pattern is consistent with the use of stablecoins as intermediate settlement assets in transactions involving several financial operations, such as exchanges or loans \citep{schar2026anatomy}. Beyond the arrival block, the estimated median holding time is shorter, but the confidence interval for the ratio includes one.

Other identified wallets also have significantly shorter median positive holding times than bridges, at $0.52\%$. Unidentified wallets combine shorter positive durations ($1.9\%$) with more frequent balanced weeks. Their estimated probability of balanced flows is $20.5$ percentage points higher than at bridges. All three of these results are statistically significant. However, we know too little about these wallets to offer a more \mbox{specific interpretation}.

\subsection{Flows around market events}\label{sec:res_dwell}

\begin{figure}[H]
\centering
\includegraphics[width=\linewidth]{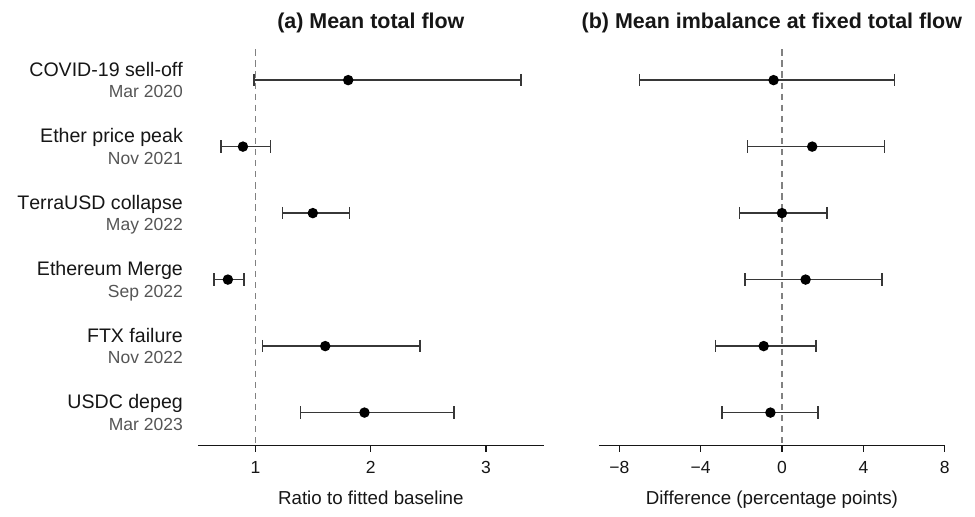}
\caption{Weekly stablecoin flows during six market events relative to their fitted baselines. Panel~(a) shows the ratio of conditional mean total flow to its fitted baseline. Panel~(b) shows the difference in mean imbalance (event minus baseline) in percentage points, holding total flow fixed at its observed value for each wallet and week. Vertical dashed lines indicate no change from baseline. Horizontal bars give $95\%$ simultaneous bootstrap confidence intervals across $24$ event coefficients in panel~(a) and six event comparisons in panel~(b).}
\label{fig:event_imbalance_changes}
\end{figure}

\Cref{fig:event_imbalance_changes} examines changes in total flow and imbalance around six market events. Four are stress episodes: the COVID-related market sell-off, the collapse of TerraUSD \citep{briola2023anatomy}, the failure of the FTX cryptocurrency exchange \citep{gillen2025ftx}, and the USDC depeg. USDC temporarily lost its dollar peg following the failure of Silicon Valley Bank \citep{sankaewtong2026tracing}. For comparison, we include the Ether price peak in November 2021 and the Ethereum Merge, a scheduled network upgrade in September~2022.

\Needspace{4\baselineskip}
Fitted mean total flow is significantly higher than its baseline during the TerraUSD collapse, the FTX failure, and the USDC depeg (\Cref{fig:event_imbalance_changes}a). During the COVID-related sell-off, the estimated increase is also substantial, although the wide confidence interval for the ratio includes one. In the two comparison periods, the estimated ratios are both below one. Total flow is significantly lower during the Merge, but at the Ether price peak the confidence interval for the ratio~includes~one.

An investor buying or selling stablecoins may see funds move largely in one direction, while the exchange handling those trades may see inflows and outflows rise together. Larger flows tend to be more closely balanced (\Cref{fig:weekly_patterns}b). We therefore compare mean imbalance during each event with its fitted baseline, holding total flow fixed for each wallet-week (\Cref{fig:event_imbalance_changes}b). Across the four stress episodes, the estimated changes in mean imbalance are close to zero or negative. All six simultaneous confidence intervals include zero. For TerraUSD, the upper limit is approximately $2.2$ percentage points. For FTX, it is less than two. The estimate for the COVID-related sell-off is less precise.

The largest estimated increase in total flow occurs during the USDC depeg. Across the nineteen stablecoins, the conditional mean nearly doubles. Yet at a given total flow, the upper confidence limit for the increase in mean imbalance is below two percentage points. An investor concerned about USDC may sell it for another dollar-denominated stablecoin. If an exchange receives USDC and pays out a similar amount of the other stablecoin from the same wallet that week, both transfers add to total flow but contribute little to net flow. The results for USDC, TerraUSD and FTX are consistent with greater demand for settlement, although we cannot distinguish the effects of these events from those of concurrent market developments.

\section{Discussion}\label{sec:discussion}

In this paper, we develop a statistical framework for studying the circulation and retention of stablecoins using blockchain transaction records. We examine how closely weekly inflows and outflows match at individual wallets and reconstruct the length of time for which incoming stablecoins are held. Between 2020 and 2024, inflows and outflows closely matched in $70.2\%$ of weekly observations with stablecoin activity. Under our reconstruction, $76.3\%$ of the approximately $\$5.77$ trillion in stablecoin inflows left the receiving wallet within 24 hours and $97.9\%$ within seven days (\Cref{tab:holding_summary}).

Our analysis illustrates the importance of examining both weekly flows and holding times when assessing the use of stablecoins for settlement. For instance, although centralised exchanges exhibit a considerably higher proportion of balanced weeks than bridges in the observed data, this difference is not statistically significant after accounting for transfer volume and other covariates. The estimated median positive holding time at exchanges, however, is only $2.2\%$ of that at bridges. An analysis of weekly flows alone would therefore overlook an important difference in the circulation of stablecoins between these two groups of wallets. For DeFi protocols and token contracts, much of the evidence for rapid circulation comes from the greater probability that funds leave the wallet in the block in which they arrive.

Our findings also have implications for interpreting changes in stablecoin transfer activity during periods of financial stress. An increase in transfer volume may arise when investors accumulate or liquidate stablecoin holdings or when financial intermediaries settle a greater volume of transactions. During three of the four stress episodes we examine, mean total flow increases significantly, with little evidence of greater imbalance at comparable transfer volumes. These results are consistent with increased demand for settlement during periods of financial stress, although we cannot distinguish the effects of individual events from those of concurrent market developments.

\Needspace{7\baselineskip}
For central banks and financial regulators interested in the use of stablecoins for payments, measures of flow imbalance and holding times can supplement existing measures of aggregate transfer volume. Identifying the participants through which funds circulate and how quickly they transfer the funds they receive can also inform assessments of liquidity requirements. An intermediary with closely matched weekly inflows and outflows may still require substantial liquidity if payments fall due before the corresponding funds arrive \citep{afonso2011precautionary}. Assessing these requirements would necessitate more detailed information on the timing of payment obligations and the funds available to meet them.

Our sample comprises Ethereum wallets selected on the basis of their Ether transfer activity. Across four alternative samples of highly active wallets, the proportion of balanced weekly observations ranges from $57.8\%$ to $80.6\%$. Bridges have the longest estimated median positive holding time across all twelve specifications considered in \Cref{sec:sensitivity}. The magnitude of the differences depends on the accounting convention and the inclusion of large wallets, particularly for DeFi protocols and token contracts. Furthermore, an intermediary may transfer stablecoins between its own wallets without any change in its customers' holdings. Linking wallets to economic entities and classifying individual transactions would help distinguish such transfers from payments between participants \citep{schar2026anatomy}.

Although we focus on dollar-denominated stablecoins on Ethereum, the statistical framework developed in this paper is applicable to other settings in which account-level transaction records are available. Given information on opening balances and the timing and amounts of transfers, one could examine differences in flow imbalance and holding times across participants in other blockchain networks and digital payment systems. Such comparisons could help establish how the circulation of funds varies across financial intermediaries, payment systems and market conditions.

The economic function of stablecoins depends in part on the participants whose activity we observe. Stablecoins held as a store of value by individual investors may circulate rapidly among the intermediaries that facilitate their transactions. Our analysis of weekly flows and holding times provides substantial evidence of the use of stablecoins for settlement among the highly active Ethereum wallets we study.

\section*{Data and code availability}
The Ethereum traces and ERC-20 token-transfer logs are publicly available through Google BigQuery's \texttt{bigquery-public-data.crypto\_ethereum} dataset. Wallet labels are drawn from public compilations of Etherscan name tags \citep{brianleect2023labels,dawsbot2026labels}.

\smallskip
\noindent The weekly wallet data, holding-time summaries, model estimates and verification code are available at \mbox{\urlstyle{same}\url{https://github.com/BenGillen1998/stablecoin-wallet-data}}.

\section*{Acknowledgements}
The authors acknowledge the Center for Advanced Research Computing (CARC) [{\urlstyle{same}\url{https://carc.usc.edu}}] at the University of Southern California for providing computing resources that have contributed to the research results reported within this publication. This research was supported by a grant from the Institute for Outlier Research in Business (iORB) at the USC Marshall School of Business.

\smallskip
\noindent The authors used Claude for coding assistance and take full responsibility for the code and its outputs.

\clearpage
\appendix
\crefalias{section}{appendix}
\crefalias{subsection}{appendix}
\numberwithin{equation}{section}
\numberwithin{table}{section}
\begingroup
\setlength{\abovedisplayskip}{2.26pt}
\setlength{\belowdisplayskip}{2.26pt}
\section{Likelihood and estimation details}\label{app:estimation_details}

In week $t$ of observation period $i$, let $L^P_{it}$, $L^F_{it}$, and $L^I_{it}$ denote the conditional likelihood contributions for wallet activity and asset use, total flow, and imbalance, respectively. Write $\boldsymbol u_i$ for the eight random intercepts and $\boldsymbol\Sigma$ for their block-diagonal covariance matrix. The~marginal~likelihood~is
\begin{equation}
L_{\mathrm{week}}(\boldsymbol\theta,\boldsymbol\Sigma)
=\prod_i\int_{\mathbb R^8}
\left\{\prod_{t\in\mathcal T_i}L^P_{it}L^F_{it}L^I_{it}\right\}
\varphi_8(\boldsymbol u_i;\boldsymbol\Sigma)\,d\boldsymbol u_i,
\label{eq:weekly_likelihood}
\end{equation}
where $\mathcal T_i$ is the set of weeks in period $i$, $\boldsymbol\theta$ contains the remaining parameters, and $\varphi_8$ is the density of $\mathcal N_8(\boldsymbol 0,\boldsymbol\Sigma)$. Independence of the random intercepts across components allows us to factor the marginal likelihood into three terms. Since these terms have no parameters in common, we maximise each separately. For imbalance, we fit two logistic regressions for the endpoints and a Gaussian regression for $\operatorname{logit}(I^S_{it})$ when $0<I^S_{it}<1$.

For inflow portion $n$, let $Z_n=\bbI\{T_n=0\}$ indicate departure in the arrival block. If $T_n>0$ and the study ends $C_n$ hours after receipt, we observe $X_n=\min(T_n,C_n)$ and the departure indicator $\delta_n=\bbI\{T_n\le C_n\}$. With $f_+$ and $S_+$ denoting the conditional density and survivor function of positive holding times, we maximise the dollar-weighted log likelihood
\begin{equation}
\begin{aligned}
\ell_{\mathrm{hold}}
={}&\sum_n v_n\{Z_n\log p_n+(1-Z_n)\log(1-p_n)\}\\
&+\sum_{n:Z_n=0}v_n\{\delta_n\log f_+(X_n\mid x_n)
+(1-\delta_n)\log S_+(X_n\mid x_n)\}.
\end{aligned}
\label{eq:holding_likelihood}
\end{equation}
A portion still held in the wallet at the end of the study is right censored and contributes $v_n\log\{(1-p_n)S_+(C_n\mid x_n)\}$ to \eqref{eq:holding_likelihood}. We assume that censoring is non-informative conditional on wallet category, stablecoin, and arrival week.

For category $g$ relative to bridges, the ratios of conditional mean total stablecoin flows and median positive holding times are
\begin{equation}
R^F_g=\exp(\alpha^{F,S}_g-\alpha^{F,S}_{\mathrm{Bridge}}),\qquad
R^T_g=\exp(\beta_g-\beta_{\mathrm{Bridge}}),
\label{eq:category_ratios}
\end{equation}
respectively, holding the other predictors fixed.

For each wallet category $g$, we average the fitted probability of balanced flows over the same set $\mathcal A$ of weekly observations with stablecoin activity. The vector $x_{it}$ contains total stablecoin flow, calendar week, the number of weeks since the observation period began and the macroeconomic covariates. From \eqref{eq:balanced_probability}, the standardised probability for category $g$ is
\begin{equation}
\widehat P_g^{B}
=\frac{1}{|\mathcal A|}\sum_{(i,t)\in\mathcal A}
\int \widehat{\Pr}\bigl(I^S_{it}<0.1\mid G_i=g,x_{it},\boldsymbol u^I\bigr)
\,d\widehat F_I(\boldsymbol u^I),
\label{eq:standardised_balance}
\end{equation}
where $\widehat F_I$ is the fitted joint distribution of the three imbalance random intercepts $\boldsymbol u^I$. We give each observation in $\mathcal A$ equal weight.

For immediate departures, we weight each inflow portion by its dollar value $v_n$. In comparing wallet categories, we retain the stablecoin $k_n$ and arrival week $w_n$ observed for each portion. Writing $\widehat p(g,k_n,w_n)$ for the fitted probability from \eqref{eq:holding_zero}, we obtain
\begin{equation}
\widehat P_g^0=\frac{\sum_n v_n\widehat p(g,k_n,w_n)}{\sum_n v_n}.
\label{eq:standardised_immediate}
\end{equation}
Both the numerator and denominator include censored portions. For each of the probabilities in \eqref{eq:standardised_balance} and \eqref{eq:standardised_immediate}, we subtract the estimate for bridges from that for category $g$ and report the difference in percentage points (\Cref{tab:category_profiles}).

\endgroup
\section{Robustness and sensitivity analyses}\label{sec:sensitivity}

\subsection{Weekly flow balance}\label{sec:sens_weekly}

In the original sample, $70.2\%$ of stablecoin-active wallet-weeks are balanced (\Cref{tab:weekly_robustness}). One of the four alternative samples in panel A comprises the next $9{,}000$ addresses in the Ether activity ranking. Each other sample contains the $1{,}000$ wallets with the most stablecoin transfer incidences, the lowest sums of Ether and stablecoin activity ranks, or the largest cumulative stablecoin flows (excluding mints and burns).

Across these samples, the share of balanced weeks ranges from $57.8\%$ to $80.6\%$. Removing the one-dollar threshold from wallet selection and weekly flows gives the same rounded share as the baseline, $70.2\%$ (panel B). Lowering the imbalance threshold from $0.1$ to $0.05$ reduces the share to $60.8\%$, while raising it to $0.2$ increases the share to $78.1\%$.

\begin{table}[!htbp]
\centering
\footnotesize
\renewcommand{\arraystretch}{1.03}
\setlength{\tabcolsep}{3pt}
\begin{tabular*}{\linewidth}{@{}l@{\extracolsep{\fill}}rrrrrrr@{}}
\toprule
 & \multicolumn{7}{c}{Balanced wallet-weeks (\%)}\\
\cmidrule(lr){2-8}
Specification & \shortstack{Centralised\\exchange} & \shortstack{Market\\maker} & \shortstack{DeFi/token\\contracts} & Bridge & \shortstack{Other\\identified} & Unidentified & All \\
\midrule
Baseline (observed) & $66.5$ & $97.4$ & $83.0$ & $40.0$ & $69.5$ & $69.8$ & $70.2$ \\
\addlinespace[2pt]
\multicolumn{8}{@{}l}{\emph{Panel A. Alternative samples}}\\
\hspace*{9pt}Ranks 1,001--10,000 & $62.5$ & $92.7$ & $66.2$ & $28.6$ & $55.7$ & $56.7$ & $57.8$ \\
\hspace*{9pt}Stablecoin activity & $68.2$ & $94.4$ & $71.4$ & $50.4$ & $74.2$ & $72.6$ & $72.2$ \\
\hspace*{9pt}Combined activity & $69.0$ & $94.1$ & $82.0$ & $40.7$ & $67.4$ & $65.2$ & $67.6$ \\
\hspace*{9pt}Stablecoin value & $65.9$ & $89.2$ & $76.1$ & $35.3$ & $72.2$ & $87.4$ & $80.6$ \\
\addlinespace[2pt]
\multicolumn{8}{@{}l}{\emph{Panel B. Flow construction}}\\
\hspace*{9pt}No $\$1$ threshold & $67.1$ & $96.5$ & $81.3$ & $37.5$ & $73.9$ & $69.7$ & $70.2$ \\
\hspace*{9pt}Balance definition $I<0.05$ & $53.8$ & $95.0$ & $81.2$ & $31.8$ & $59.0$ & $59.1$ & $60.8$ \\
\hspace*{9pt}Balance definition $I<0.2$ & $76.2$ & $98.9$ & $84.5$ & $51.7$ & $79.5$ & $78.5$ & $78.1$ \\
\addlinespace[2pt]
\multicolumn{8}{@{}l}{\emph{Panel C. Imbalance distributions}}\\
\hspace*{9pt}Logit-normal (primary model) & $51.3$ & $87.3$ & $85.6$ & $46.2$ & $55.8$ & $66.7$ & $64.8$ \\
\hspace*{9pt}Ordered beta & $35.2$ & $71.5$ & $55.1$ & $24.4$ & $29.6$ & $54.8$ & $47.6$ \\
\hspace*{9pt}Gamma on odds & $48.8$ & $86.6$ & $84.2$ & $45.1$ & $57.3$ & $68.8$ & $65.2$ \\
\hspace*{9pt}Three-part beta & $46.8$ & $79.5$ & $76.9$ & $35.6$ & $53.1$ & $62.6$ & $59.6$ \\
\bottomrule
\end{tabular*}
\par
\captionsetup{position=bottom}
\caption{Percentage of stablecoin-active wallet-weeks with balanced flows ($I<0.1$ unless otherwise indicated). The baseline and panels A and B report observed proportions. Panel C reports fitted probabilities standardised over the same wallet-weeks.}
\label{tab:weekly_robustness}
\end{table}

In panel C, the logit-normal, Gamma on odds, and three-part beta models share both endpoint regressions. For $0<I<1$, they assume a normal distribution for $\operatorname{logit}(I)$, a Gamma distribution for $I/(1-I)$, and a beta distribution for $I$, respectively. The ordered beta model uses one predictor for both endpoint probabilities and the interior mean. In all four models, market makers and DeFi/token contracts have the two highest fitted probabilities of balanced flows and bridges the lowest.

\subsection{Holding times}\label{sec:sens_holding}

The baseline in \Cref{tab:holding_robustness} uses the full sample, transaction-first FIFO accounting, a logit model for immediate departure, and a censored lognormal model for positive durations. The wallet exclusions (panel A) remove selected addresses and refit both components of the holding time model. The first check excludes the five largest recipients by total recorded stablecoin inflow. The next two exclude the three largest DeFi wallets and the two largest bridges, respectively. In these two checks we rank wallets within each category by the dollar value of inflows contributing to the positive holding-time model.

Panel B provides estimates under accounting conventions other than transaction-priority FIFO. Last-in-first-out (LIFO) draws on the most recent dated receipts first, while proportional accounting draws on each dated receipt in proportion to its outstanding value. Both retain the transaction-priority convention, i.e.\ matching outflows to inflows within the same transaction before matching held stablecoin reserves. Age priority consumes the opening balance and then the earliest receipts (as in FIFO), but without favouring transfers within a transaction. Block-priority FIFO matches remaining inflows and outflows within a block before drawing on earlier balances.

We also provide alternative distribution results for the holding time model. Panel C compares the logit link in \eqref{eq:holding_zero} with probit and complementary log-log links. Panel D provides log-logistic and Weibull distributions for positive holding times as compared to the lognormal distribution in \eqref{eq:holding_nonzero}.

Bridges have the longest estimated median positive holding time in all twelve specifications. The differences are particularly sensitive to excluding the two largest bridges and, for DeFi/token contracts, the three largest wallets in that category.

\begin{table}[!htbp]
\centering
\footnotesize
\renewcommand{\arraystretch}{1.05}
\setlength{\tabcolsep}{2pt}
\begin{tabular*}{\linewidth}{@{}l@{\extracolsep{\fill}}rrrrr@{\hspace{10pt}}rrrrr@{}}
\toprule
 & \multicolumn{5}{c}{\shortstack{Immediate departure\\Difference from bridges (pp)}} & \multicolumn{5}{c}{\shortstack{Positive holding time\\Coefficient $\beta_g-\beta_{\mathrm{Bridge}}$}}\\
\cmidrule(lr){2-6}\cmidrule(lr){7-11}
Specification & CEX & \shortstack{Market\\maker} & DeFi & \shortstack{Other\\identified} & Unidentified & CEX & \shortstack{Market\\maker} & DeFi & \shortstack{Other\\identified} & Unidentified\\
\midrule
Baseline & $-30.5$ & $8.4$ & $55.6$ & $-4.1$ & $26.0$ & $-3.83$ & $-6.42$ & $-2.15$ & $-5.26$ & $-3.95$ \\
\addlinespace[3pt]\multicolumn{11}{@{}l}{\emph{Panel A. Wallet exclusions}}\\
\hspace*{9pt}Top five excluded & $-30.6$ & $-9.6$ & $56.3$ & $-5.9$ & $21.7$ & $-3.47$ & $-5.91$ & $-1.95$ & $-5.07$ & $-3.87$ \\
\hspace*{9pt}Top three DeFi excluded & $-31.3$ & $8.4$ & $68.4$ & $-5.5$ & $25.8$ & $-3.82$ & $-6.42$ & $-4.38$ & $-5.25$ & $-3.95$ \\
\hspace*{9pt}Top two bridges excluded & $-47.5$ & $-8.6$ & $38.7$ & $-21.0$ & $9.0$ & $-2.08$ & $-4.68$ & $-0.40$ & $-3.51$ & $-2.20$ \\
\addlinespace[3pt]\multicolumn{11}{@{}l}{\emph{Panel B. Accounting conventions}}\\
\hspace*{9pt}LIFO & $-27.5$ & $40.3$ & $59.2$ & $-1.2$ & $25.0$ & $-3.23$ & $-5.00$ & $-3.70$ & $-4.14$ & $-3.44$ \\
\hspace*{9pt}Proportional & $-27.5$ & $40.3$ & $59.2$ & $-1.2$ & $25.0$ & $-3.84$ & $-5.42$ & $-2.09$ & $-5.10$ & $-3.93$ \\
\hspace*{9pt}Age priority & $-25.3$ & $14.0$ & $48.6$ & $-2.9$ & $30.1$ & $-3.54$ & $-6.15$ & $-3.54$ & $-5.03$ & $-3.76$ \\
\hspace*{9pt}Block-priority FIFO & $-27.5$ & $40.3$ & $59.2$ & $-1.2$ & $25.0$ & $-3.79$ & $-5.31$ & $-1.89$ & $-5.21$ & $-3.93$ \\
\addlinespace[3pt]\multicolumn{11}{@{}l}{\emph{Panel C. Links for immediate departure}}\\
\hspace*{9pt}Probit & $-31.8$ & $7.4$ & $51.9$ & $-3.6$ & $24.5$ & $-3.83$ & $-6.42$ & $-2.15$ & $-5.26$ & $-3.95$ \\
\hspace*{9pt}Complementary log-log & $-29.3$ & $13.6$ & $50.1$ & $-4.9$ & $27.5$ & $-3.83$ & $-6.42$ & $-2.15$ & $-5.26$ & $-3.95$ \\
\addlinespace[3pt]\multicolumn{11}{@{}l}{\emph{Panel D. Distributions of positive holding times}}\\
\hspace*{9pt}Log-logistic & $-30.5$ & $8.4$ & $55.6$ & $-4.1$ & $26.0$ & $-4.13$ & $-6.80$ & $-2.59$ & $-5.45$ & $-3.93$ \\
\hspace*{9pt}Weibull & $-30.5$ & $8.4$ & $55.6$ & $-4.1$ & $26.0$ & $-4.25$ & $-6.78$ & $-2.99$ & $-3.98$ & $-3.71$ \\
\bottomrule
\end{tabular*}
\par
\captionsetup{position=bottom}
\caption{Holding times relative to bridges. The first five columns of estimates give differences in immediate-departure probabilities in percentage points. The last five give log ratios of median positive holding times. Negative values in these columns indicate shorter holding times than at bridges. CEX and DeFi denote centralised exchanges and DeFi/token contracts, respectively.}
\label{tab:holding_robustness}
\end{table}

\section{Data construction and wallet classification}\label{app:data_construction}

\subsection{Wallet classification}

On September~12, 2026, we obtained Etherscan name tags from the account and token files of \citet{brianleect2023labels} and the address file of \citet{dawsbot2026labels}. We matched $456$ addresses automatically and identified four more by inspecting contract code and checking who created the contracts. Of the identified addresses, we classify $127$ as centralised exchanges, $30$ as market makers, $112$ as DeFi/token contracts, and $55$ as bridges. The other $136$ form a separate group. No label matched the $540$ unidentified addresses.

Exchange tags indicate centralised exchanges and bridge or rollup tags indicate bridges. We assign decentralised exchange, aggregator, lending, staking, and marketplace tags to DeFi, and maximal extractable value (MEV) bot and market-making tags to market makers. For $33$ identified addresses, we use keywords in the tags to distinguish exchanges, bridges, and DeFi. In all, $107$ protocol addresses and five token contracts make up the DeFi/token contract category.

The other identified wallets comprise $33$ mining pool or block builder addresses and $103$ with labels outside our rules, including smaller exchanges, custodians, payment services, protocols, and bridges.

\subsection{Transfer records and token identifiers}

We exclude \texttt{DELEGATECALL} traces because they can record a value without a further transfer of Ether. When selecting wallets, we count eligible native Ether transfers at both endpoints, including transfers that wrap or unwrap Ether. For weekly flows, however, we remove the corresponding native Ether transfers between each wallet and the Wrapped Ether (WETH) contract, retaining the contract's own records.

The one-dollar threshold applies to individual transfers in both wallet selection and weekly flows. It reduces the influence of unsolicited transfers, test transactions, residual sweeps, and, for stablecoins, address poisoning \citep{guan2024poisoning,tsuchiya2025poisoning}.

The nineteen US dollar stablecoins are USDC, USDT, DAI, BUSD, USDe, TUSD, FDUSD, USDP, FRAX, crvUSD, sUSD, GUSD, LUSD, MIM, PYUSD, GHO, DOLA, USDD, and alUSD. We include the historical TUSD and sUSD contracts.

\clearpage
\renewcommand{\bibfont}{\raggedright\urlstyle{same}}
\bibliographystyle{abbrvnat}
\bibliography{ref}

\end{document}